\documentclass[conference]{IEEEtran}
\IEEEoverridecommandlockouts
\usepackage{algorithm} 
\usepackage{cite}
\usepackage{array}
\usepackage{amsmath,amssymb,amsfonts}
\usepackage{booktabs} 
\usepackage{makecell} 
\usepackage{graphicx}  
\usepackage{subcaption} 
\usepackage{caption}
\usepackage{textcomp}
\usepackage{xcolor}
\usepackage{colortbl} 
\usepackage{wrapfig}
\usepackage{bbm}
\usepackage{algpseudocodex}
\usepackage{stfloats}

\def\BibTeX{{\rm B\kern-.05em{\sc i\kern-.025em b}\kern-.08em
    T\kern-.1667em\lower.7ex\hbox{E}\kern-.125emX}}
\begin{document}

\title{Enhanced Parameterized Deep Q-network for Hybrid Charging Control in Airship-Anchored Multi-UAV Networks
}

\author{\IEEEauthorblockN{
A K M Salman Hosain,
Liyuan Zhang,
and Ran Zhang} \\
\IEEEauthorblockA{Department of Electrical and Computer Engineering, 
University of North Carolina at Charlotte, USA}
\IEEEauthorblockA{Email: \{$ahosain, lzhang51, rzhang8$\}@charlotte.edu}
}

\maketitle

\begin{abstract}
Multi-unmanned aerial vehicle (UAV) networks are fundamentally constrained by limited onboard battery capacities. As ground charging facilities are often unavailable around UAV mission sites, this paper studies airship-anchored mid-air recharging where a large-payload airship carrying high-capacity energy sources sustains a UAV fleet for remote data collection. We formulate a multi-UAV charging scheduling problem that jointly maximizes connectivity and minimizes age of information (AoI) of the sensors under limited charging resources and stochastic UAV energy consumption. In particular, the problem involves a mixed discrete-continuous decision space, including discrete decisions on UAV charging requests, and continuous decisions on power allocation among airship chargers and UAV admission priorities that balance between sensor AoI and charging urgency. To solve this problem, we propose a learning-based method, i.e., enhanced parameterized deep Q-network (E-PDQN). E-PDQN features a conditional actor network on the discrete actions, and decoupled discrete-continuous exploration to handle the mixed decision space. Simulations show that compared to the benchmarks, E-PDQN achieves superior performance in long-term return and the robustness to the stochastic UAV energy consumption.

\end{abstract}



\section{Introduction}
\label{sec:intro}

Multi-unmanned aerial vehicle (UAV) networks (MUNs) have become a
key technology for remote data collection, particularly in mountainous, disaster-stricken, or
otherwise infrastructure-poor regions where terrestrial connectivity
is unavailable\cite{han2024spatial}. However, their limited onboard battery capacities force
frequent interruptions for recharging, which fundamentally impacts the mission endurance. 
A common remedy is to deploy nearby recharging facilities. 
Existing studies on UAV recharging have predominantly
focused on charging from the ground\cite{wang2021multi,wang2022mobile}, 
assuming the availability of stationary or vehicle-mounted charging infrastructure. Such an assumption, however, is often not the case in remote and hazardous environments where MUNs are most valuable.  

A promising alternative is mid-air charging (MAR), where UAVs get charged in the air. Two representative approaches are solar charging, where UAVs harvest energy through onboard photovoltaic panels\cite{wang2023optimal}, and UAV-to-UAV charging, where charger UAVs load energy from ground stations and replenish mission UAVs via wireless power transfer\cite{zhu2022aerial}. However, the former is strongly constrained by daylight availability and harvesting capability, while the latter introduces additional coordination complexity, extra energy cost on charger UAVs, and still relies on ground facilities. These limitations motivate the exploration of long-endurance, self-sufficient airborne charging platforms, such as airships, together with tailored strategies for joint fleet control and charging scheduling.

Airships offer strong potentials for supporting MAR\cite{hochstetler2016lighter}. Relying on helium buoyancy, airships can stay airborne above mission sites with low energy consumption. The low mobility creates favorable conditions for UAVs to approach and land safely. Their large payload capacities also allow them to carry high-capacity energy storage systems. All these features enable continuous MAR for day-scale operations. This effectively reduces UAV commuting energy, avoids dependence on ground charging facilities, and improves operational flexibility and service continuity of MUNs. Beyond serving as airborne energy carriers, airships can also function as communication hubs and edge servers for MUN tasking. With emerging UAV docking techniques on airships\cite{goldschmid2025autonomous}, modern airships provide an attractive platform for long-endurance UAV MAR.

Limited studies have investigated the use of airships to support UAV operations. Some works~\cite{tang2025dnn,tang2025task,gupta2025hybrid} have explored airships as UAV carriers, communication hubs, or backup computing nodes, or used an airship to support a tethered drone for prolonged remote monitoring. Despite these pioneering efforts, the use of airships to charge MUNs in the air, and more critically the joint control of fleet operations and charging coordination over a long mission horizon, remain largely unexplored. \textit{To this end}, this paper studies airship-anchored MAR to support multi-UAV remote data collection. We address the joint problem of UAV service provisioning, UAV charging coordination, and charging power allocation. Our objective is to jointly maximize connectivity and minimize AoI for sensors while sustaining MUN under limited airship charging resources and stochastic UAV energy consumption.

Solving the problem is challenging. \textit{First}, data collection tightly couples with energy dynamics: 
more serving UAVs improve connectivity and information freshness but drain
onboard energy faster, increasing future UAV depletion risk given limited charging resources. 
Under stochastic UAV energy consumption over a long time horizon, these coupled decisions make direct optimization intractable and thus motivate a
learning-based solution. \textit{Second}, the decision space is \textit{hybrid}. UAV charging decisions are discrete, whereas
airship charging power splitting is continuous. Existing deep reinforcement learning (DRL) methods conventionally force a hybrid problem into one mold by discretizing continuous decisions or relaxing discrete ones. The parameterized deep Q-network (P-DQN)~\cite{xiong2018parametrized} was proposed to directly work on hybrid decision spaces. By innovatively 
exploiting the dependence between discrete and continuous decisions, P-DQN achieves better convergence performance. However, its original design suffers from dimension explosion and false gradients issues. To tackle these challenges, our contributions are three-fold:

\begin{itemize}
\item \textbf{Architecture and problem formulation.} We propose an airship-anchored MAR architecture for long-endurance MUN operation. The problem is formulated as long-horizon stochastic optimization where the controller jointly decides UAV charging/serving scheduling, and how charging power budget should be allocated. The formulation captures stochastic UAV battery evolution, sensor AoI dynamics, hybrid decision structure, and practical limits of charging resources.
 
\item \textbf{DRL-based solution with enhanced PDQN (E-PDQN) design.} We design an E-PDQN based DRL framework to directly couple UAV charging coordination with charging-power allocation and charging-AoI balancing. Unlike conventional PDQN which simultaneously generates continuous actions for all discrete actions, the E-PDQN policy network produces only the continuous action set for a selected discrete action. This design prevents dimension explosion at output and enables action-specific policy optimization. As a result, the design eliminates irrelevant cross-action gradients and focuses more on learning discrete-continuous dependency, thus improving learning and sample efficiency. 
To enhance training stability under stochastic UAV energy consumption, the design further incorporates target networks and decoupled learning exploration for critic and policy networks.
 
\item \textbf{Simulation validation.} Extensive simulations compare E-PDQN against 4 benchmarks including conventional PDQN from different performance aspects. 
The results demonstrate the advantages of the proposed E-PDQN in greedy return and the robustness to UAV energy stochasticity to avoid UAV depletion.
\end{itemize}
 
The remainder of this paper is organized as follows.
Sec.~\ref{sec:system_model} describes the system model.
Sec.~\ref{sec:problem_formulation} formulates the problem.
Sec.~\ref{sec:rl} details the E-PDQN-based solution.
Sec.~\ref{sec:results} presents simulation results, and
Sec.~\ref{sec:con} concludes the paper.
 


\section{System Model}
\label{sec:system_model}

\begin{figure}[t]
    \centering
    \includegraphics[width=\linewidth]{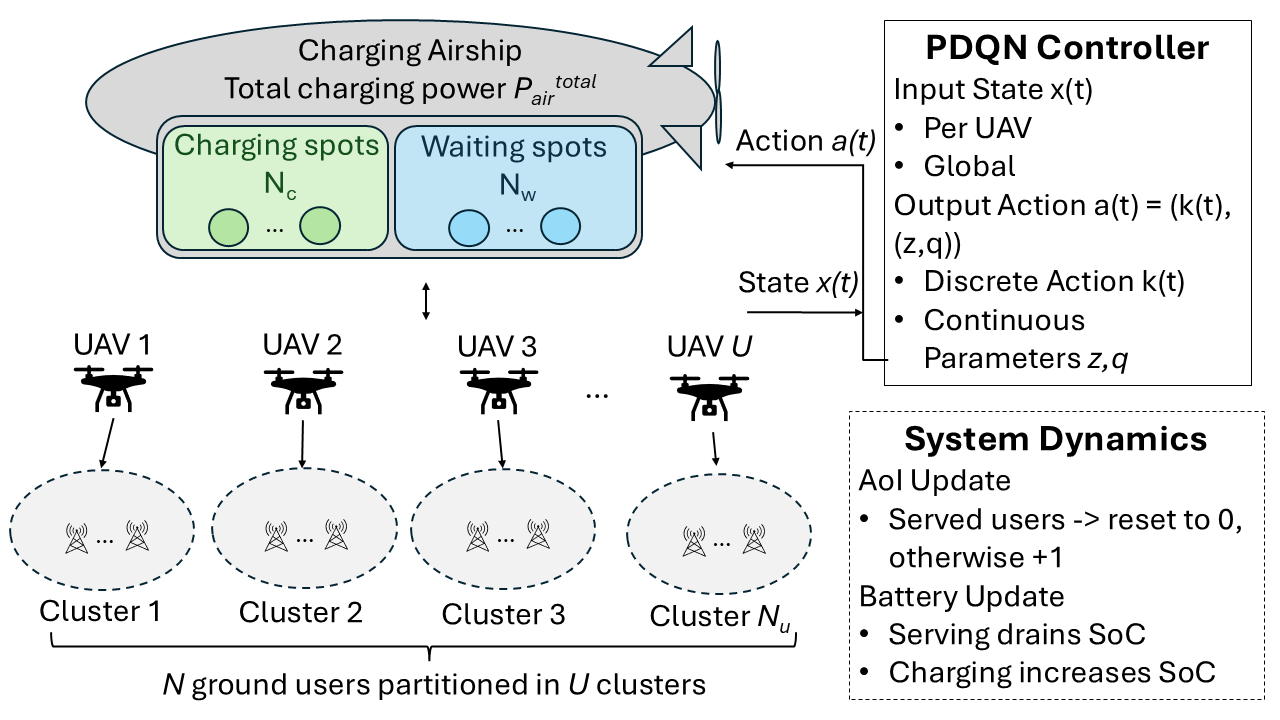}
    \caption{System model of the airship-assisted multi-UAV charging and service network.}
    \label{fig:system_model}
\end{figure}

We consider a charging airship with limited charging and docking capacity supporting a MUN. The MUN collects data from a set of stationary ground sensors over a remote area $\mathcal{A}$. The overall system architecture is illustrated in Fig.~\ref{fig:system_model}.

\subsection{Network Model and Time Structure}
\label{subsec:network_model}

The MUN consists of a set of UAVs indexed by
$u \in \mathcal{U}\triangleq\{1,\ldots,U\}$ serving at a fixed altitude. A set of $N$ ground sensors indexed by
$n\in\mathcal{N}\triangleq\{1,\ldots,N\}$ is deployed throughout area $\mathcal{A}$.
An airship with $N_{\mathrm{c}}$ charging spots and
$N_{\mathrm{w}}$ waiting spots hovers at a higher altitude. 
The $N$ ground sensors are partitioned into $U$ service groups following $k$-means clustering method. 
Let $\mathcal{N}_u \subseteq \mathcal{N}$ denote the set of sensors assigned
to UAV~$u$. When UAV $u$ serves, it moves around its $N_u$ sensors to collect data. 
The time horizon is slotted into $T$ decision
slots indexed by $t\in\{0,1,\ldots,T-1\}$, each with duration
$\Delta t$~seconds.


At each slot $t$, every UAV $u\in\mathcal{U}$ is in one of the three operating modes: \textit{\textbf{Serve}}, \textit{\textbf{Wait}}, or \textit{\textbf{Charge}}. 
Let $\mathcal{U}_{\mathrm{srv}}(t)$, $\mathcal{U}_{\mathrm{wat}}(t)$, and
$\mathcal{U}_{\mathrm{chg}}(t)$ denote the sets of UAVs in
the corresponding modes at slot~$t$, which satisfies the following constraints:
\begin{equation}
\big|\mathcal{U}_{\mathrm{chg}}(t)\big| \le N_{\mathrm{c}},~\big|\mathcal{U}_{\mathrm{wat}}(t)\big| \le N_{\mathrm{w}},~\forall\, t,
\end{equation}

\subsection{Energy and Charging Model}
\label{subsec:energy}
 
\noindent\textbf{Battery dynamics.}
Each UAV $u$ carries an identical battery of energy capacity
$E_{\max}$~\textit{Wh}. Let $b_u(t)\in[0,100]$ denote its
state-of-charge (SoC) in percentage.
The per-slot SoC change $\eta_u(t)\in[-100,100]$ drives the recursion
\begin{equation}
b_u(t+1) \;=\; \mathrm{clip}_{[0,100]}\!\big(\,
b_u(t)+\eta_u(t)\,\big).
\label{eq:soc_update}
\end{equation}

\noindent\textbf{Service-mode energy consumption.}
When UAV $u$ serves, it drains its battery according to a stochastic power consumption model that captures the uncertainty arising from its varying operating conditions\cite{abeywickrama2018empirical}. Denote its instantaneous power consumption at time $\tau$ as $P^{srv}_u(\tau)$, 
the resulting per-slot SoC change (in percentage) is
\begin{equation}
\eta_u^{\mathrm{srv}}(t)=
-\,{\int_{\Delta t} P_u^{\mathrm{srv}}(\tau)\,d\tau}/{E_{\max}}\,\times 100.
\label{eq:serve_drain}
\end{equation}
A UAV with $b_u(t) = 0$ is declared \emph{depleted}. It cannot serve and is treated as a
hard failure in the optimization objective.
 
\noindent\textbf{Waiting-mode energy.}
In \textsc{wait} mode, the UAV is docked but not actively charged. $\eta_u^{\mathrm{wat}}(t)=0$, i.e., its SoC is held constant.
 
\noindent\textbf{Charging-mode energy.}
The airship charging has limited per-UAV charging rate, i.e., $P_{\max}^{\mathrm{uav}}$, and total charging budget, i.e., $P_{\mathrm{tot}}^{\mathrm{air}}$. Their SoC equivalents per slot are
\begin{align}
r_{\max}^{\mathrm{uav}}
&\triangleq
{P_{\max}^{\mathrm{uav}}\,}/
{E_{\max}}\times 100,
\text{ per-UAV cap.}
\label{eq:single_cap}\\
r_{\mathrm{tot}}^{\mathrm{air}}
&\triangleq
{P_{\mathrm{tot}}^{\mathrm{air}}\,}/
{E_{\max}}\times 100.
\text{ total airship cap. }
\label{eq:total_cap}
\end{align}
We consider that $P_{\max}^{\mathrm{uav}} < P_{\mathrm{tot}}^{\mathrm{air}}
< N_{\mathrm{c}}P_{\max}^{\mathrm{uav}}$. When $|\mathcal{U}_{\mathrm{chg}}(t)|\ge 2$ the
airship power budget is \emph{split} across charging UAVs,
which is one of the two continuous decision dimensions.

Let $\mathcal{U}_{\mathrm{chg}}(t)=\{u_1,u_2,\cdots,u_{N_c}\}$, where the charging UAVs are ordered according to the priority rule of Sec.~\ref{subsec:priority}. Given a power-split vector $\textbf{z}(t)=(z_1,z_2,\cdots,z_{N_c})$ where $\sum_i{z_i}=1$, the airship first determines the charging rates at slot $t$ for each charging spot as 
\begin{equation}
r_{u_i}(t)=\min\{{P^{air}_{tot}z_i}/{E_{max}}\times100,\,r_{\max}^{\mathrm{uav}}\},
\;i = 1\sim N_c
\label{eq:cap_split}
\end{equation}
The allocated charging rate should be capped by the per-UAV charging limit in \eqref{eq:single_cap}. The leftover budget $r^{air}_{tot}-\sum_i{r_{u_i}(t)}$ is reallocated to the unsaturated charging UAVs up to the cap according to their priorities. Therefore, 
for UAV $u$ in \textsc{charge} mode, its SoC update is
\begin{equation}
\eta_u^{\mathrm{chg}}(t)=
\min\!\Big\{\,(r_u(t)+r_u^{re}(t))\Delta_t,\;100-b_u(t)\,\Big\}.
\label{eq:charge_delta}
\end{equation}
where $r_u^{re}(t)$ denotes the reallocated charging rate to UAV $u$. When $|\mathcal{U}_{\mathrm{chg}}(t)|=1$, the single charging UAV is
allocated with the maximum charging rate $r_{\max}^{\mathrm{uav}}$ directly.
 
\subsection{Age-of-Information (AoI) Modeling}
\label{subsec:aoi}
We consider a discrete-time AoI model with a time-step resolution. When UAV $u\in\mathcal{U}_{\mathrm{srv}}(t)$, all the sensors in the set $\mathcal{N}_u$ will be served and their AoI will be refreshed to 0; otherwise, their AoI will increase by 1 time step. As a result, the AoI dynamics of sensor $n$ is given as
%
%
\begin{equation}\label{eq:aoi_dynamics}
    A_n(t+1) = \left\{
    \begin{array}{l}
         0,\text{ if }n\in\mathcal{N}_u ~\&~ u\in\mathcal{U}_{\mathrm{srv}}(t),\\
         \min\{A_n(t)+1,\,T\},\text{ otherwise.}
    \end{array}\right.
\end{equation}




\section{Problem Formulation}\label{sec:problem}
\label{sec:problem_formulation}
We aim to jointly maximize sensor connectivity and minimize sensor AoI in expectation over stochastic UAV serving power consumption. The decision variables include stepwise UAV charging, waiting, and serving decisions, and charging power allocation, subject to limited airship charging/waiting spots, charging rate caps, and UAV sustainability constraints. The formulation is given as follows.

\vspace{-0.16in}
{\small
\begin{equation}\nonumber
\begin{array}{l}
  \max\limits_{\mathcal{U}_{\mathrm{srv}}(t),\,\mathcal{U}_{\mathrm{chg}}(t),\,\mathbf{z}(t)}
   \mathbb{E}_{P^{srv}_u(t)}\left[\lambda_1\sum\limits_{u\in\mathcal{U}_{srv}(t)}\mathcal{N}_u(t)\right.\\
   \quad\quad\quad\quad\quad\quad\quad\quad\quad\quad\quad\quad\quad\quad\left.-\lambda_2 \bar A(t)-\lambda_3 \hat A(t)\right]\quad\quad\;\;\text{(P)}\\
  \text{s.t.}\quad\quad\quad
   \text{SoC dynamics}~\eqref{eq:soc_update}\eqref{eq:serve_drain}\eqref{eq:charge_delta}, \;
\text{AoI dynamics}~\eqref{eq:aoi_dynamics},\quad\quad\;\;\text{(P-a)}\\
\quad\quad\quad\quad\quad\quad|\mathcal{U}_{\mathrm{chg}}(t)|\le N_{\mathrm{c}},\;\;
|\mathcal{U}_{\mathrm{wat}}(t)|\le N_{\mathrm{w}},\;\;\forall t,\quad\quad\;\;\text{(P-b)}\\
\quad\quad\quad\quad\quad\quad0\le b_u(t)\le 100,\;\;\forall\,u\in\mathcal{U},\,\forall t,\quad\quad\quad\quad\quad\;\;\text{(P-c)}\\
\quad\quad\quad\quad\quad\quad\quad z(t)\!\in\![z_{\min},z_{\max}]^{N_c},
\;\;\forall t. \quad\quad\quad\quad\quad\quad\;\;\;\text{(P-d)}\\
\end{array}
\end{equation}
}

In (P), $\bar A(t)\triangleq\frac{1}{N}\sum_{n\in\mathcal{N}}A_n(t)$ denotes the average sensor AoI, $\hat A(t)\triangleq\max_{n\in\mathcal{N}} A_n(t)$ denotes the maximum sensor AoI, and $\lambda_1$, $\lambda_2$, and $\lambda_3$ are weighting factors. 
Constraint (P-a) defines the evolution of UAV battery SoC and sensor AoI over time. Constraint (P-b) ensures that the numbers of charging and waiting UAVs do not exceed the charging and waiting capacities, respectively, at the airship. Constraint (P-c) enforces the valid SoC range of each UAV battery. Constraint (P-d) restricts the power allocation vector $\textbf{z}(t)$ to its feasible range $[z_{\min},z_{\max}]^{N_c}$. 
The optimization problem depicts the tradeoff between UAV charging performance and data collection performance, captures the stochastic power consumptions of serving UAVs, and aims at time-sequential decision making over a long time horizon. To make the problem tractable, a DRL algorithm based on enhanced PDQN is designed in the next section.


\section{Design of the E-PDQN-based DRL Framework}
\label{sec:rl}

%

\subsection{Hybrid Discrete-Continuous Action Space}
\label{subsec:action_space}
 
The above model has two distinct decision components per slot.
First, a \emph{discrete bit vector}
\begin{equation}
\mathbf{k}(t)=\big(k_1(t),\ldots,k_U(t)\big)\in\{0,1\}^{U}
\label{eq:bit_action}
\end{equation}
in which $k_u(t)=1$ requests UAV~$u$ to dock at the airship (charging/waiting) and $k_u(t)=0$ puts it in
\textsc{serve}. We index $\textbf{k}(t)$ by an
integer $k(t)\in\mathcal{K}\triangleq\{0,1,\ldots,2^U-1\}$ via
$k(t)=\sum_{u=1}^{U} k_u(t)\,2^{u-1}$, so that $\mathbf{k}(t)$
and $k(t)$ represent a same
discrete decision. $k(t)$ is then converted to a one-hot vector ($\mathbf{1}_{k(t)}\in\{0,1\}^{2^U}$) and fed into the neural network.
 
Second, a \emph{continuous parameter vector}
\begin{equation}
\boldsymbol{\theta}(t)=\big(\textbf{z}(t),\,\textbf{q}(t)\big)\in
[z_{\min},z_{\max}]^{N_c}\times[q_{\min},q_{\max}]^U
\label{eq:cont_action}
\end{equation}

Here, $\textbf{z}(t)$ controls the charging-power split between charging UAVs, while $q(t)$ controls the battery-AoI priority weight for each UAV which is used in the airship admission rule specified in Subsection \ref{subsec:priority}. The complete per-slot action is
\begin{equation}
a(t)\triangleq\big(k(t),\boldsymbol{\theta}(t)\big)\in
\mathcal{A}.
\label{eq:joint_action}
\end{equation}
 
\subsection{System State}
\label{subsec:state}

We consider both cluster-level AoI $A_u(t)$ (which is equal to $A_n(t),\;n\in\mathcal{N}_u$) and the network level AoI summaries, i.e., the network mean AoI and maximum AoI, defined as


\begin{equation}
\bar A(t)\triangleq\frac{1}{N}\sum_{n\in\mathcal{N}}A_n(t),
\quad
\hat A(t)\triangleq\max_{n\in\mathcal{N}} A_n(t).
\label{eq:network_aoi}
\end{equation}
Squared variants $\bar A^{(2)}(t)$ and
$\hat A^{(2)}(t)$, are used in the reward to penalize stale users more heavily. 

\noindent\textbf{State space features.} The slot-$t$ system state summarizes the per-UAV and global
quantities:
{\small
\begin{equation}
\begin{array}{l}
\mathbf{x}(t)=
\Big(\,
\big\{b_u(t),\,\mathbf{e}_u(t),\,A_u(t)\big\}_{u\in\mathcal{U}},
\;\boldsymbol{\rho}(t),\;\bar A(t),\,\hat A(t)
\Big),
\end{array}
\label{eq:state}
\end{equation}
}
where $\mathbf{e}_u(t)\in\{0,1\}^{3}$ is the one-hot encoding of the UAV operating mode, and
\begin{equation}
\boldsymbol{\rho}(t)=\Big(
\tfrac{N_{\mathrm{c}}-|\mathcal{U}_{\mathrm{chg}}(t)|}{N_{\mathrm{c}}},\,
\tfrac{N_{\mathrm{w}}-|\mathcal{U}_{\mathrm{wat}}(t)|}{N_{\mathrm{w}}},\,
\tfrac{t}{T},\,
\tfrac{1}{100}\min_{u}b_u(t)
\Big)
\label{eq:global_features}
\end{equation}
encodes the airship spot availability, mission-time fraction, and the
minimum UAV SoC. 

\subsection{Reward function.} 
At each slot, the agent
receives a reward composed of four normalized, weighted
terms:
\begin{equation}
\!\!r(t)=
w_{\mathrm{c}}\rho_{\mathrm{c}}(t)
-w_{\bar A}\rho_{\bar A}(t)
-w_{\hat A}\rho_{\hat A}(t)
-w_{\mathrm{d}}\rho_{\mathrm{d}}(t),
\label{eq:reward}
\end{equation}
with the normalized scores
\begin{equation}
\begin{array}{ll}
\rho_{\mathrm{c}}(t) &=
{\sum_{u\in\mathcal{U}_{srv}(t)}{|\mathcal{N}_u|}}/{N},
\\
\rho_{\bar A}(t) &=
\min\!\Big\{{\bar A^{(2)}(t)}/{(\bar A^{\star})^{2}},\,1\Big\},
\\
\rho_{\hat A}(t) &=
\min\!\Big\{{\hat A^{(2)}(t)}/{(\hat A^{\star})^{2}},\,1\Big\},
\\
\rho_{\mathrm{d}}(t) &=
{|\{u\!\in\!\mathcal{U}: b_u(t\!+\!1)\!=\!0\}|}/{U}.
\end{array}
\end{equation}
Here $\rho_{\mathrm{c}}(t)$ is the fraction of served sensors, quantifying sensor connectivity; $\rho_{\bar A}(t),\rho_{\hat A}(t)$ are squared penalties for mean and maximum overall sensor AoI, respectively, with $\bar A^{\star}$ and $\hat A^{\star}$ being constant AoI targets; $\rho_{\mathrm{d}}(t)$ is the fraction of UAVs that have
been depleted at slot~$t$, penalizing UAV deaths; and $(w_{\mathrm{c}},w_{\bar A},w_{\hat A},w_{\mathrm{d}})$ are positive constant weights.


\subsection{E-PDQN Architecture}
\label{subsec:pdqn_arch}
\begin{figure}[t]
    \centering
    \includegraphics[width=1\linewidth]{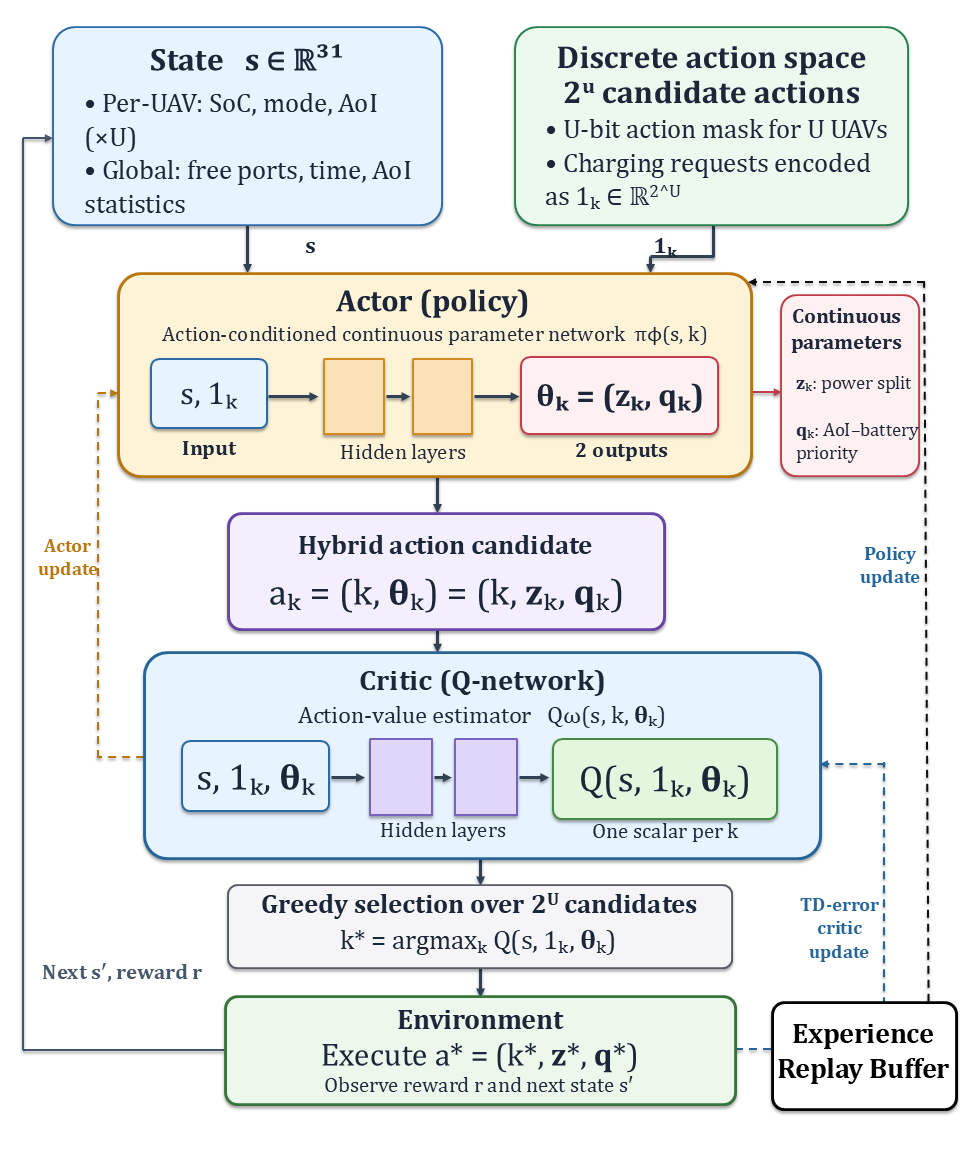}
    \caption{Architectural overview of E-PDQN.}
    \label{fig:epdqn_archi}
\end{figure}

An architectural overview of E-PDQN is illustrated in Fig.~\ref{fig:epdqn_archi}. 
The parameterized action space demands two
coupled function approximators:
(i)~a \emph{parameter actor}
$\pi_{\boldsymbol{\phi}}(\mathbf{\textbf{x}},k)\to\boldsymbol{\theta}=\{\textbf{z},\textbf{q}\}$
that outputs the continuous parameters
\emph{conditioned on} a discrete action, and
(ii)~a \emph{critic}
$Q_{\boldsymbol{\omega}}(\mathbf{x},k,\boldsymbol{\theta})\to\mathbb{R}$
that scores the resulting joint action. 

The integer index $k\in\mathcal{K}$ is presented to both networks
as a one-hot vector
$\mathbf{1}_{k}\in\{0,1\}^{2^U}$, with $(\mathbf{1}_{k})_{j}=1$ iff
$j=k$. 
The parameter actor $\pi_{\boldsymbol{\phi}}(\mathbf{\textbf{x}},k)$ is a deep neural network. It serves as a learnable mapper to capture the dependency between discrete and continuous policies,
outputting a continuous policy $\boldsymbol{\theta}_k=(\textbf{z}_k,\textbf{q}_k)$ based on the state $\textbf{x}$ and discrete policy $\textbf{1}_k$. The critic network  maps the
concatenated input $[\mathbf{x},\mathbf{1}_{k},\boldsymbol{\theta}_k]$
to a scalar state-action value $Q_{\boldsymbol{\omega}} (\mathbf{x},k,\boldsymbol{\theta})$. The greedy policy is a one-dimensional argmax:
\begin{equation}
k^{\star}(\mathbf{x})=
\!\arg\!\max_{k\in\mathcal{K}}\!
Q_{\boldsymbol{\omega}}\!\big(\mathbf{x},\,k,\,
\boldsymbol{\theta}_k=\pi_{\boldsymbol{\phi}}(\mathbf{x},k)\big),
\label{eq:greedy}
\end{equation}
followed by $\boldsymbol{\theta}^{\star}=
\pi_{\boldsymbol{\phi}}(\mathbf{x},k^{\star})(x)$.

With this design, the actor network serves as both a continuous policy generator and a discrete-continuous action mapper, while the critic network serves
as both a state-action evaluator and a discrete policy generator. 
In the original P-DQN implementation, the Q-value of discrete action $k$ depends on the continuous parameters of all discrete actions: $Q_k=Q_\omega(\textbf{x},\boldsymbol{\theta_1},\ldots,\boldsymbol{\theta}_K)$. Therefore, during actor training, gradients such as
${\partial Q_k}/{\partial \boldsymbol{\theta}_j},\;j\neq k$ 
may be nonzero, even though \(\boldsymbol{\theta}_j\) is irrelevant to the execution of action \(k\), leading to false gradients. The proposed action-conditioned architecture eliminates this problem by ensuring that each action-value estimate depends exclusively on the continuous policy associated with the corresponding discrete action.


\subsection{Target Networks and Decoupled Learning Exploration}
\label{subsec:target}

We maintain target copies $\pi_{\phi'}$ and $Q_{\omega'}$ of both networks for value-target stabilization. Following Double-Q learning, the next-step discrete action is selected by the online networks and evaluated by the target networks. 

For decoupled exploration, E-PDQN applies different randomness to discrete and continuous actions. The discrete action follows an $\epsilon$-greedy strategy, selecting a random action with probability $\epsilon$ and the greedy action from (17) otherwise. The exploration probability decays as
\begin{equation}
\epsilon(n)=\epsilon_{\min}+(1-\epsilon_{\min})e^{-n/D_\epsilon},
\end{equation}
where $\epsilon_{\min}=0.05$ and $D_\epsilon=8000$.

Independent Gaussian noise $\boldsymbol{\eta}\sim\mathcal{N}(\mathbf{0},0.1^2 I)$ is added to the actor-generated continuous actions:
\begin{equation}
\tilde{\boldsymbol{\theta}}=
\operatorname{clip}_{[0,1]^2}
\left(\pi_\phi(x,k^\star)+\boldsymbol{\eta}\right).
\end{equation}
When a random discrete action is selected, its continuous actions are instead sampled uniformly from $[0,1]^{N_c+U}$. The parameters are then mapped to their feasible ranges. 
\subsection{Airship Priority Rule for Charge Admission}
\label{subsec:priority}
 
As the airship has at most $N_{\mathrm{c}}$ charging spots and 
$N_{\mathrm{w}}$ waiting spots, we adopt a tunable scoring rule that mixes two intuitions:
charging-urgency and AoI-urgency.
Let $q(t)\in[q_{\min},q_{\max}]\subset[0,1]$ be a AoI-urgency weight. For each
candidate UAV $u$, the airship computes
\begin{align}
\phi_u^{\mathrm{chg}}(t) &= 1-{b_u(t)}/{100},
\label{eq:need_score}\\
\phi_u^{\mathrm{AoI}}(t)  &= \min\{
A_u^2(t)\,/\,
A_{\max}^{2},\;1\},
\label{eq:urg_score}\\
\phi_u(t) &= \big(1-q(t)\big)\,\phi_u^{\mathrm{chg}}(t)
+ q(t)\,\phi_u^{\mathrm{AoI}}(t),
\label{eq:combined_score}
\end{align}
where~\eqref{eq:need_score} captures charging urgency,
\eqref{eq:urg_score} captures normalized cluster-level
AoI urgency, and \eqref{eq:combined_score} interpolates the
two. The candidate set is then sorted in descending order of
$\phi_u(t)$, with ties broken by lower SoC. The top
$N_{\mathrm{c}}$ candidates enter \textsc{charge} mode and the next
$N_{\mathrm{w}}$ enter \textsc{wait} mode. By tuning $q(t)$, the policy can strategically balance between charging urgency 
($q(t)\!\to\!q_{\min}$) and AoI urgency
($q(t)\!\to\!q_{\max}$).

\begin{table}[t]
\vspace*{6pt}
\centering
\caption{Main Simulation Parameters}
\label{tab:params}
\renewcommand{\arraystretch}{1.15}
\begin{tabular}{ll}
\hline
\textbf{Parameter} & \textbf{Value}\\
\hline
Number of UAVs and sensors ($U$, $N$) & ($5$, $100$)\\
Slots per episode $T$ , slot length $\Delta t$ & $50$ , $10$~min\\
Battery capacity $E_{\max}$ & $125$~Wh\\
Nominal serve power $P^{srv}_{nom}$ / noise $\sigma_p$ & $300$~W / $\pm 45$~W\\
Per-UAV charge cap $P_{\max}^{\mathrm{uav}}$ & $500$~W\\
Airship budget $P_{\mathrm{tot}}^{\mathrm{air}}$ & $600$~W\\
Charging / waiting spots $(N_{\mathrm{c}},N_{\mathrm{w}})$ & $(2,2)$\\
Reward weights
$(w_{\mathrm{c}},w_{\bar A},w_{\hat A},w_{\mathrm{d}})$
& $(1.00,1.20,2.00,1.20)$\\
AoI targets $(\bar A^{\star},\hat A^{\star})$, $A_{max}$ & $(3,6)$~slots, 50\\
Discount $\gamma$ / soft-update $\tau$ & $0.99$ / $0.005$\\
Actor / critic hidden width & $256$ / $384$\\
Learning rate (actor / critic) & $5\!\times\!10^{-5}$ / $10^{-4}$\\
Training episodes & $50{,}000$\\
\hline
\end{tabular}
\end{table}


\section{Numerical Results}
\label{sec:results}

We evaluate the proposed E-PDQN under the system parameters summarized in Table~I. Although UAV power consumption depends on various factors, accurately characterizing these dependencies is beyond the scope of this work. Instead, we adopt a bounded uniform distribution around the nominal power consumption to capture stochastic energy fluctuations. The model is given as
\begin{equation}
\begin{array}{l}
P_u^{\mathrm{srv}}(t)=\big[P_{\mathrm{nom}}^{\mathrm{srv}}+\xi_u(t)\big]^+,
\quad \xi_u(t)\sim\mathcal{U}(-\sigma_p,\sigma_p),
\end{array}
\label{eq:stoch_serve_eval}
\end{equation}
where $P_{\mathrm{nom}}^{\mathrm{srv}}=300$~W and $\sigma_p=45$~W. An episode terminates when a UAV is depleted or the 50-slot horizon is reached. 

\begin{table*}[!b]
\caption{Final greedy-policy performance over ten test episodes (mean $\pm$ sample standard deviation).}
\label{tab:policy_comparison}
\centering
\scriptsize
\setlength{\tabcolsep}{4.4pt}
\renewcommand{\arraystretch}{1.15}
\begin{tabular}{lccccc}
\hline
\textbf{Metric} & \textbf{E-PDQN} & \textbf{DDQN} & \textbf{DDPG} & \textbf{Original P-DQN} & \textbf{Hybrid PPO}\\
\hline
\textbf{Greedy episodic return}
  & $\mathbf{8.67\pm0.54}$ & $7.36\pm1.63$ & $7.85\pm0.52$ & $4.08\pm1.21$ & $3.40\pm0.02$\\
Connectivity score $\rho_c$
  & $0.4395\pm0.0048$ & $0.4313\pm0.0058$ & $0.4344\pm0.0036$ & $0.4153\pm0.0087$ & $0.5571\pm0.0088$\\
Mean-AoI score $\rho_{\bar A}$
  & $0.1071\pm0.0045$ & $0.1103\pm0.0049$ & $0.1060\pm0.0029$ & $0.1356\pm0.0068$ & $0.0502\pm0.0031$\\
Maximum-AoI score $\rho_{\hat A}$
  & $0.0684\pm0.0030$ & $0.0722\pm0.0069$ & $0.0751\pm0.0021$ & $0.0768\pm0.0065$ & $0.0262\pm0.0041$\\
UAV-depletion score $\rho_d$
  & $0.0008\pm0.0017$ & $0.0018\pm0.0024$ & $0.0000\pm0.0000$ & $0.0050\pm0.0039$ & $0.0244\pm0.0012$\\
Net reward per executed slot
  & $0.1733\pm0.0108$ & $0.1525\pm0.0243$ & $0.1570\pm0.0104$ & $0.0931\pm0.0184$ & $0.4151\pm0.0193$\\
\hline
\end{tabular}
\end{table*}

\subsection{Benchmark Algorithms}
We consider four baselines: \emph{DDQN}, original \emph{P-DQN}, \emph{DDPG} \cite{lillicrap2015continuous} and \emph{Hybrid PPO} \cite{fan2019hybrid}. \emph{DDQN} decides discrete UAV charging decisions with fixed charging power split and admission -priority parameter at $z$=$q$=0.5. \emph{DDPG} and \emph{Hybrid PPO} provide additional policy-gradient baselines that jointly decide the charging scheduling and continuous-control parameters.

\subsection{Training Convergence}

\begin{figure}[!t]
    \centering
    \includegraphics[width=\columnwidth]{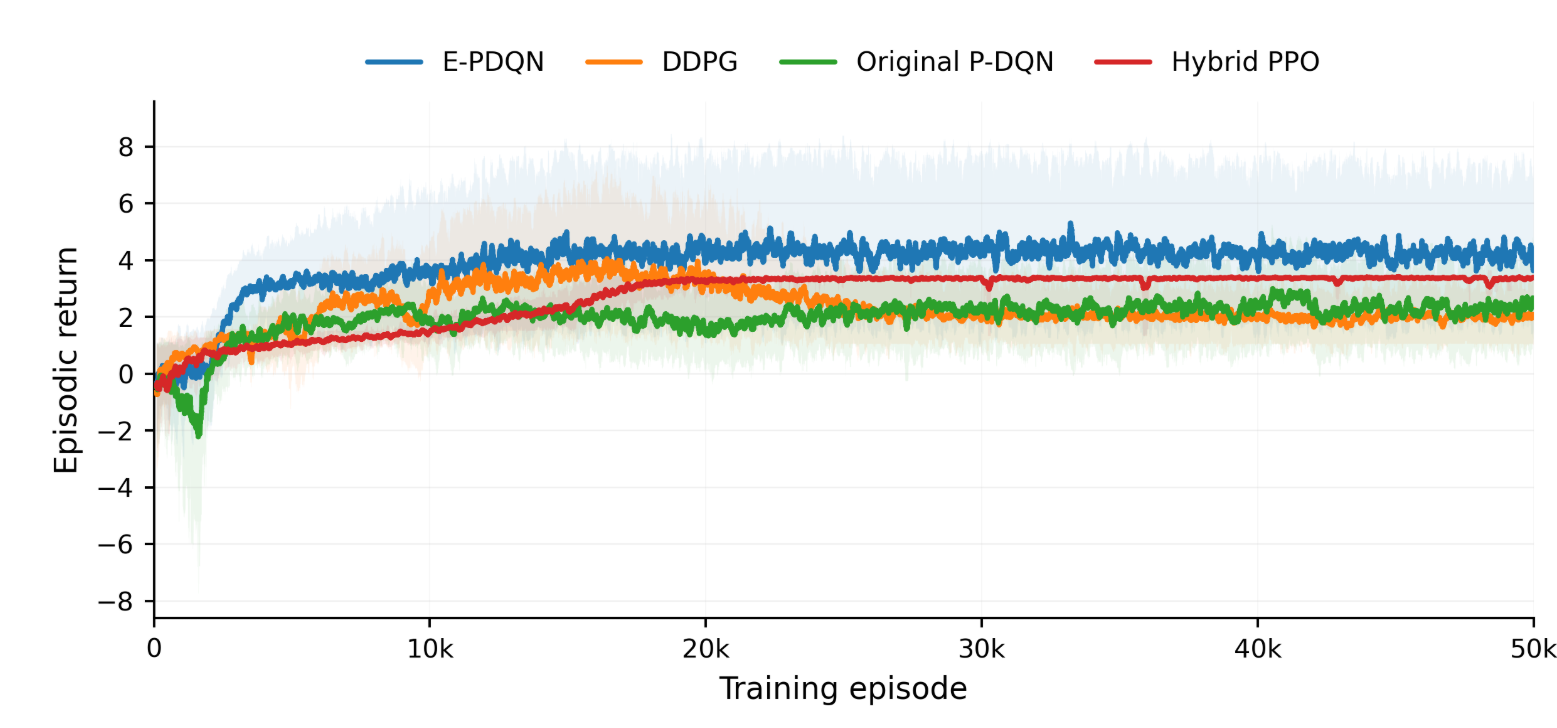}
    \caption{Training convergence of E-PDQN and benchmark algorithms over 50,000 episodes. Solid curves represent 100-episode moving-average (MA100) returns.}
    \label{fig:training_convergence}
\end{figure}

Fig.~\ref{fig:training_convergence} compares the training returns of E-PDQN and three benchmark algorithms over 50,000 episodes. The solid curves represent the 100-episode moving averages (MA100), while the shaded regions indicate the rolling 10th--90th percentile ranges of episodic returns.

E-PDQN demonstrates rapid initial improvement and maintains the highest moving-average return throughout most of the training process. DDPG initially improves but subsequently experiences a decline in its moving-average return. Original P-DQN exhibits comparatively lower returns throughout training. Hybrid PPO improves more gradually and eventually stabilizes at a lower return than E-PDQN. Although the algorithms exhibit different levels of variability in episodic returns, E-PDQN consistently achieves superior moving-average training performance.

\subsection{Final-Policy Performance}
Table~\ref{tab:policy_comparison} reports the sample mean and standard deviation across ten greedy test episodes. The episodic return and the breakdown scores for different reward components are included. For test episode $i$ with realized duration $T_i$, we report the unweighted component score from the episodic return averaged over $T_i$ steps. 
Due to the averaging, a large component score per time step does not necessarily imply a better performance since the episode may end early. In such a situation, the achieved policy goes too greedy to sustain all the UAVs to the end. 

\emph{Cumulative return.} E-PDQN achieves the highest mean episodic return, $8.67$, outperforming DDPG, DDQN, original P-DQN, and Hybrid PPO by $10.38\%$, $17.79\%$, $112.17\%$, and $155.14\%$, respectively. Moreover, E-PDQN exhibits almost the lowest standard deviation (except hybrid PPO with over low return), demonstrating great robustness to stochastic UAV energy consumption. The performance gap of original P-DQN indicates the issue of false gradients. 


\emph{Component score.} Among the top-3 methods (E-PDQN, DDQN, and DDPG), the connectivity score and mean AoI score are very close, whereas E-PDQN achieves the smallest maximum AoI score. 
Among all the methods, E-PDQN is the second lowest in UAV depletion score, indicating better long-horizon energy sustainability under the considered simulation conditions. Among all the 10 tests, there are only 2 UAV deaths at the final step. These results highlight the importance of balancing immediate service
quality with long-term fleet sustainability. 
This can be observed through the net reward per executed step: $0.1733\pm0.0108$ for E-PDQN, $0.1525\pm0.0243$ for DDQN, $0.1570\pm0.0104$ for DDPG, and $0.0931\pm0.0184$ for P-DQN. The numerical distinction between per-slot and cumulative return is especially important when early termination is observed.

\subsection{Policy Behavior and Architectural Implications}

\begin{figure}[!t]
    \centering
    \includegraphics[width=\columnwidth]{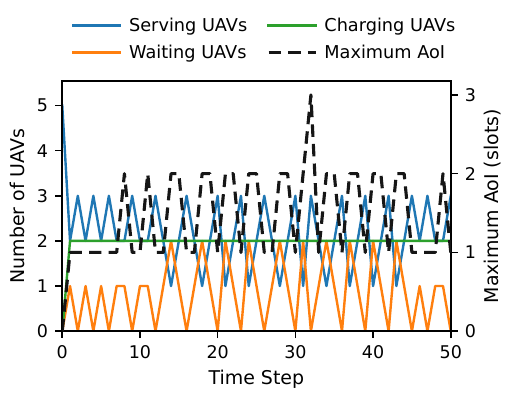}
    \caption{UAV operating-mode counts (left axis) and maximum covered-sensor AoI (right axis) during a representative E-PDQN greedy test episode.}
    \label{fig:uav_modes_aoi}
\end{figure}

Fig.~\ref{fig:uav_modes_aoi} illustrates the UAV operating-mode counts and maximum sensor AoI during a representative E-PDQN greedy test episode. The numbers of serving, charging, and waiting UAVs vary dynamically as the policy balances data collection and battery replenishment. Meanwhile, the maximum AoI remains bounded throughout the mission. These results demonstrate the ability of E-PDQN to adaptively coordinate UAV operations while maintaining information freshness and long-term fleet sustainability.


\section{Conclusions}
\label{sec:con}
In this paper, we have studied an airship-anchored mid-air recharging architecture for long-endurance multi-UAV data collection under limited charging resources and stochastic UAV energy consumption. The problem has been formulated as a hybrid discrete-continuous stochastic optimization, jointly maximizing sensor connectivity and minimizing sensor AoI while sustaining the UAV fleet. An enhanced PDQN (E-PDQN) framework with an action-conditional parameter actor that learns both the discrete charging decision and the continuous airship power-split and charge-priority parameters. Simulation results have demonstrated the advantages of E-PDQN in balancing between UAV charging and data collection as well as the robustness to stochastic UAV energy consumption.


\bibliographystyle{IEEEtran}
\bibliography{main}

\end{document}